\documentclass[journal]{IEEEtran}
\usepackage{amsmath,amsfonts}
\usepackage{algorithmic}
\usepackage{algorithm}
\usepackage{array}
\usepackage[caption=false,font=normalsize,labelfont=sf,textfont=sf]{subfig}
\usepackage{textcomp}
\usepackage{stfloats}
\usepackage{url}
\usepackage{verbatim}
\usepackage{graphicx}
\usepackage{cite}
\begin{document}

\title{Winclave: Cross-Process SGX Enclave Hijacking}

\author{%
    \begin{minipage}[t]{0.49\textwidth}
        \centering
        Zev Levy-Stevenson\\[0.4em]
        \small
        Ben-Gurion University of the Negev, Israel\\
        Faculty of Computer and Information Science\\
        zevle@post.bgu.ac.il
    \end{minipage}%
    \hfill
    \begin{minipage}[t]{0.49\textwidth}
        \centering
        Mordechai Guri\\[0.4em]
        \small
        Ben-Gurion University of the Negev, Israel\\
        Faculty of Computer and Information Science\\
        gurim@post.bgu.ac.il
    \end{minipage}%
    \thanks{This work has been submitted to the IEEE for possible
    publication. Copyright may be transferred without notice,
    after which this version may no longer be accessible.}
}

\markboth{}%
{Shell \MakeLowercase{\textit{et al.}}: TODO Fix this}

\maketitle

\begin{abstract}
While Windows allows a process to create Intel Software Guard Extensions (SGX) enclaves, a type of trusted execution environment (TEE), in the address space of another process, the security implications of this capability have received little research attention. This paper presents \textit{Winclave}, a process hijacking technique that leverages cross-process enclave creation to redirect legitimate enclave execution to an attacker-controlled enclave. Unlike conventional Windows process injection techniques, Winclave requires neither remote thread creation nor DLL injection, relying instead on the corruption of writable SGX software development kit (SDK) metadata. Once the victim performs a legitimate enclave entry, execution is redirected to the attacker's enclave, which can leverage previously demonstrated enclave primitives to manipulate host execution. We implement proof-of-concept attacks against applications developed with both the Intel and Open Enclave SDKs. We compare Winclave with implementations of established process injection techniques using telemetry collected from System Monitor (Sysmon) and Event Tracing for Windows (ETW), showing that it generates substantially fewer commonly monitored events while achieving the same goals. Finally, we analyze existing defenses against malicious enclaves and propose SGXProxy, a mitigation that confines malicious enclaves by entering them through a proxy enclave, significantly reducing the attack surface with moderate run time overhead.
\end{abstract}

\section{Introduction}
\IEEEPARstart{T}{rusted} execution environments (TEEs) are a common feature in modern computer processors, offering a secure environment in which sensitive code can be executed and sensitive data can be stored. Intel Software Guard Extensions (SGX) are a core part of Intel’s TEE offerings and have been extensively researched since they were introduced in 2015, with a focus on their security properties. SGX implements a reverse-sandbox paradigm, protecting a sensitive workload from an untrusted environment. The TEE that SGX provides is called an \textit{enclave}, and it is aimed at protecting user-mode code and data from other programs running on the system, as well as malicious operating systems and hypervisors.
Many applications secured by SGX enclaves have been developed in the past, including EnclaveDB\cite{priebe2018enclavedb}, a secure database engine, secureTF\cite{quoc2020securetf}, a secure machine learning framework, and SOTER\cite{soter2022}, a secure model inference engine. 

Most prior research on the security of SGX enclaves has centered on discovering and exploiting vulnerabilities in the implementation of the TEE. These vulnerabilities range from leaking secrets\cite{sgaxe2020}\cite{sgxpectre2019} to taking control of an enclave using code-reuse techniques\cite{guarddilemma2018}.
On the offensive side, limited research has focused on the use of enclaves, and TEEs in general, as platforms for hiding and protecting malicious activity on a system\cite{schwarz2017malware}\cite{schwarz2019practical}\cite{Bhudia2021-ff}\cite{zhang2021see}. TEEs are attractive candidates for hiding malware and other malicious activity, since the threat model the TEEs address is similar to the threat model under which malware executes. In both cases, a less privileged environment is interested in protecting itself from a stronger, privileged environment which may be trying to investigate the trusted environment. In the case of malware, executing code in an enclave can hide suspicious behavior, keep sensitive artifacts such as encryption keys safe, and complicate forensic memory investigation.

Among the existing research on the use of enclaves as a platform for hiding malware, most work has focused on SGX enclaves in Linux, while very little prior work has specifically addressed SGX enclaves in Windows and their relevance to malware developed for this operating system.  Additionally, most of the proposed defenses against malicious enclaves are also designed to operate on Linux systems \cite{zhang2021see}\cite{sgxjail2019}.

\subsection{SGX Software Development Kits}
SGX enclaves are typically developed using SDKs which provide an API for developers who want to incorporate enclaves in their software. SDKs handle both the creation of enclaves and the subsequent transitions in and out of the enclave. As part of this process, the SDKs store metadata about the enclave. One critical piece of metadata is the address of the thread control structure (TCS). The TCS is a per-thread data structure in the enclave memory which contains, among other things, the entry point into the enclave. The address of a TCS is a parameter passed to the \texttt{EENTER} instruction, used to enter the enclave, effectively establishing the first instruction that will execute in the enclave. We identify this mechanism as a critical point for intervention and investigate options for controlling the TCS used during enclave entry. Note that the API for enclave creation for Linux and Windows differs, primarily in that while in the Windows kernel enclaves can be created in other processes, in the Linux kernel they cannot.

Previous research has shown that abuse of the instructions by which the processor enters and exits the enclave can allow a malicious enclave to take control of the process in which the enclave is executing \cite{zhang2021see}\cite{sgxjail2019}. This is possible because code inside the enclave executes the instruction which invokes the exit from the enclave, and this instruction takes the address to exit to as a parameter. By pointing this parameter to the address of a code gadget, an attacker can utilize return-oriented programming (ROP) to execute arbitrary code.

\subsection{Enclave Processes}
While SGX enclaves can be loaded and initialized from another process, the actual instruction that enters the enclave must be executed from within the process that the enclave was created in. Previous research dealt with threat models where an enclave was either replaced with a malicious enclave or tampered with to include malicious code, in which case the host intentionally entered the enclave. However, that research did not consider the possibility of cross-process enclave creation, and the ability to trigger entry into such enclaves remains unexplored.

\subsection{Our Contributions}
In this paper, we focus on the possibilities that arise from cross-process enclave creation in Windows and new process injection vectors that can utilize this feature. Process injection techniques are a common component of malware targeting Windows, since they allow attackers to execute code as if they were a legitimate process. Most of these techniques, such as Process Hollowing and Process Herpaderping\cite{herpaderping2020}, exploit standard Windows APIs to inject code into a legitimate process. Common antivirus, endpoint detection and response (EDR), and forensic tools monitor these APIs in an attempt to detect and stop process injection.

Cross-process enclave creation enables the injection of enclave memory and code into other processes. We show that when these processes use enclaves through SDKs, the memory corruption of the TCS address can allow an attacker to hijack those enclaves and eventually take control of the host process by abusing the enclave exit mechanism. We also investigate whether this process injection technique, which we refer to as Winclave, is monitored by logging services, how this monitoring compares to the monitoring of other process injection techniques, and whether previously introduced defenses against malicious enclaves are effective against the technique.

The main contributions of this paper are:
\begin{itemize}
    \item We introduce Winclave, a new technique for cross-process enclave hijacking and process injection in Windows that does not require remote thread creation or DLL injection.
    \item We implement proofs of concept (PoCs) for cross-process enclave hijacking and process injection for processes using both the Intel and Open Enclave SDKs, by corrupting accessible control flow metadata.
    \item We collect and compare the types and number of events generated by log sources (Sysmon and ETW, common sources of information for EDRs and forensic software), when executing Winclave and other known process injection techniques.
    \item We assess the effectiveness of previously proposed defenses for malicious enclaves against Winclave.
    \item We propose SGXProxy, an additional layer of defense, and demonstrate its effectiveness against Winclave. We also implement a PoC of this defense for some enclave use cases.
\end{itemize}

\section{Background}\label{sec_background}

\subsection{Intel SGX}

Intel Software Guard Extensions is a set of instructions introduced by Intel in 2015 and added to some Intel processors. SGX provides a TEE, called an enclave, enabling the execution of sensitive code in untrusted environments, even when privileged system components may be malicious \cite{hoekstra2013using}. 

\begin{figure}
    \centering
    \includegraphics[width=0.5\linewidth]{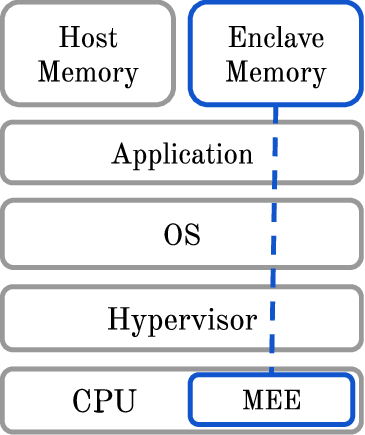}
    \caption{The general architecture of SGX enclaves. Enclave memory is only decrypted by the MEE when executing in enclave mode, and the CPU checks accesses to enclave memory.}
    \label{fig:sgx_arch}
\end{figure}

From a hardware perspective, SGX enclaves rely on the existence of a protected memory region. Code executed in this region is protected at runtime. This protection is enforced through two primary mechanisms \cite{mckeen2013innovative}: (1) access checks performed by the CPU, which prohibit all access to enclave memory by non-enclave components, regardless of privilege level; and (2) the Memory Encryption Engine (MEE), which encrypts and decrypts memory evicted to the untrusted DRAM. To execute code and access data within the enclave, the processor uses dedicated instructions to enter `enclave mode.' Other enclave operations, such as exiting or retrieving enclave-specific keys, are also performed via dedicated processor instructions. The general architecture of SGX enclaves is presented in Fig. \ref{fig:sgx_arch}.

Enclaves are loaded into the protected memory region by the host operating system, and their signatures are verified to ensure that the enclave has not been modified. The initially loaded enclave is visible to the host, and may include a loader responsible for decrypting the enclave’s code when the code is considered sensitive.

In the past, SGX enclaves could only be launched in production environments after being signed with keys issued to enclave developers by Intel. SGX Flexible Launch Control (FLC), introduced as part of SGX2 in 2018, enables the launch of enclaves signed by third-party keys. Most cloud providers which offer SGX-capable machines, such as Microsoft Azure, now support SGX2 and FLC.

\subsection{SGX Instruction Set}

There are two basic instructions which each have leaf functions that are called to manage and run the enclave \cite{intel2014progref}. \texttt{ENCLS} is used for system functions that manage and debug the enclave: \texttt{ECREATE}, \texttt{EADD}, \texttt{EINIT}, etc. \texttt{ENCLU} is used for unprivileged functions that the user can call to use the enclave: \texttt{EENTER}, \texttt{EEXIT}, \texttt{ERESUME}, etc.

There are a number of important data structures that are involved in creating and using enclaves. One of these structures is the TCS \cite{intel2014progref}. Each TCS in memory corresponds to a thread executing in the enclave. The TCS stores per-thread metadata which is preserved across enclave entry and exit, including the offset of the entry point in the enclave. This entry point is where the enclave will start to execute from after being entered, and it is stored in the TCS, which is passed to the \texttt{EENTER} instruction. Each enclave can have multiple TCSs for different threads running inside the enclave. 

\subsection{SGX API and SDKs}
Enclave creation and initialization are implemented in the Windows kernel via the Windows API, which provides the following interfaces for building SGX enclaves: \texttt{CreateEnclave}, \texttt{LoadEnclaveData}, and \texttt{InitializeEnclave}\cite{windowsapi2024}. Notably, these interfaces accept a process handle parameter, allowing one process to create enclaves in another process. These API functions are not commonly called by code written by developers and instead are wrapped by the SGX Enclave Common Loader API\cite{intelref2024commonref}, an Intel API implemented in Windows by \texttt{sgx\_common\_enclave.dll}, which does not include a parameter for a process handle.

SGX enclave development is usually done via SDKs which provide a more user-friendly API for creating and calling into enclaves. The two relevant SDKs for using enclaves on Windows are Open Enclave \cite{openenclave} and the official Intel SDK (note that unlike the Linux version, the Windows version of this SDK is not open-source). Both SDKs eventually make calls through the \texttt{sgx\_common\_enclave.dll} API in order to create enclaves, and implement the entering and exiting of enclaves as part of the SDK.

\subsection{Process Injection Attacks}
Process injection attacks on Windows aim to execute attacker-controlled code within another process. Executing code in another process can be useful for malware, allowing it to avoid detection by acting as a legitimate process. Additionally, code executing in another process inherits the permissions of the attacked process which may be useful as well. Numerous process injection techniques such as DLL injection, thread hijacking, and process hollowing have been demonstrated in prior work. Many of these techniques use legitimate features in unintended ways to achieve their goal. Antivirus and EDR products therefore often utilize observable signals like module loads, suspicious API sequences, changes to memory protections, and dynamic code creation. Many previous studies have focused  on traditional process injection attacks and defenses \cite{herpaderping2020}\cite{doppel2017blackhat}\cite{process2025pietro}.

\subsection{Malicious Enclaves}
Malicious applications of SGX enclaves have been hypothesized since they were introduced\cite{goodbadugly}. The main motivation for using enclaves for malicious applications is that code and data in enclaves are not accessible from outside of the enclave. This limits the ability of EDR programs to monitor the code executing in the enclave and the ability of forensic tools to investigate the memory of a suspicious process during and after exploitation.
These malicious applications differ from some known attacks on SGX enclaves such as SGAxe\cite{sgaxe2020}, SGXpectre\cite{sgxpectre2019}, and SmashEx\cite{smashex2021} in terms of their threat model. Those attacks target the enclave from the host to extract secrets and keys, unlike techniques that use the enclave to attack the host or leverage it as a tool while attacking the host.

The scope and real-world feasibility of using TEEs, and specifically SGX enclaves, offensively have been debated. Some critics \cite{Kucuk2022-al}\cite{costan2016intel} argue that the feasibility of this is low due to fundamental limitations on enclaves.

The main limitations on using enclaves as part of malware are that (1) enclaves cannot execute system calls directly, requiring the malware to exit to the host instead, and that (2) enclave initialization is limited by the enclave launching policy defined on the machine. While these limitations are substantial, they may not be completely relevant in a real-world situation. For example, the malicious pattern that an attacker wants to avoid exposing to the system may not present itself in monitored system calls. As for the launching policy, the introduction of FLC in SGX2 allows for much more liberal launch policies which may be used in real-world cloud and enterprise configurations.

\section{Related Work}
Both trusted and isolated environments have been used to hide malicious behavior. Prior research has shown that malware (rootkits) can be hidden in virtual machines\cite{subvirt2006} and hypervisors\cite{mandiantesxi2022}. Previous work has also shown that SGX enclaves can be used offensively in several settings. Unlike hypervisors, SGX enclaves execute in user mode within user processes. While this limits their abilities, this part of the computing ecosystem also enables simpler delivery and execution of the malware. Most prior work on malicious applications of enclaves has focused on Linux systems, with a more limited body of knowledge on malicious use cases for enclaves and possible defenses on Windows systems.

Bhudia et al. \cite{Bhudia2021-ff} demonstrated that SGX enclaves can enhance ransomware attacks by helping attackers securely manage their encryption keys and develop enclave-based malware. They showed that moving key generation (both asymmetric and symmetric) and encryption operations into enclaves prevents commonly used memory forensics tools from extracting the ransomware keys.

Schwarz et al. (2017) \cite{schwarz2017malware} used an SGX enclave as an offensive platform for attacking co-located enclaves via side channels. Separately, Schwarz et al. (2019) \cite{schwarz2019practical} introduced a new type of malware that can attack the host from within the enclave.
The authors presented a new threat model in which the attacker only controls a malicious enclave without the support of a host application. Under this threat model, the enclave needs to read the memory of the host application in order to attack it and write data to the host’s memory in order to take control of the host. By using these techniques, the attacker can alter the host’s stack and build a ROP chain and execute arbitrary code as the host. 

Konrad \cite{konrad2024} explored the use of the Windows enclave-creation API as a process-injection vector. When using the Windows API to execute a payload, they found that the limitations that require calling the enclave from within the process and the lack of system APIs available from within the enclave were not aligned with their threat model. They also considered utilizing the Windows API to allocate memory for a payload but ultimately were unable to execute the allocated memory.

Table \ref{tab:prior_work_summary} summarizes prior work on malicious applications of SGX enclaves.

\begin{table}
    \caption{Summary of prior work on malicious applications of SGX enclaves }
    \centering
    \begin{tabular}{|>{\centering\arraybackslash}p{0.32\linewidth}|>{\centering\arraybackslash}p{0.13\linewidth}|>{\centering\arraybackslash}p{0.4\linewidth}|}\hline
           Name of Paper&  Year Published&  Attacks Described\\\hline
  Malware guard extension: Using SGX to conceal cache attacks \cite{schwarz2017malware}& 2017&Side-channel attacks between one enclave and another.\\\hline 
  Practical Enclave Malware with Intel SGX \cite{schwarz2019practical}& 2019&Enclaves taking control of a host process by altering host memory and \texttt{EEXIT} abuse.\\\hline
 RansomClave: Ransomware key management using SGX \cite{Bhudia2021-ff}& 2021&Ransomware backed by keys stored in SGX enclaves.\\\hline
    \end{tabular}
    \label{tab:prior_work_summary}
\end{table}

Previous work has also proposed defenses against malicious enclaves.
Nguyen and Ganapathy proposed EnGarde\cite{engarde2017}, a system for achieving mutual trust between a cloud provider and clients wanting to execute enclaves on the platform. Their system enforces security policies at the time of enclave provision by a cloud provider and offers the provider a minimal amount of information in order to confirm that the enclave is not malicious.

Weiser et al. \cite{sgxjail2019} described possible primitives for malicious enclaves and proposed SGXJail, a sandbox environment for executing untrusted third-party enclaves. SGXJail confines the actual execution of the enclave to a separate process which does not have direct access to the host process and has limited system call abilities. The authors implemented a PoC based on  a memory region shared by the host and the executing process and \texttt{seccomp} sandboxing to limit the process executing the enclave. This sandboxing can prevent a malicious enclave that has taken over the sandboxed process from accessing information from the host process and prevent access to most system APIs.

Zhang et al. \cite{zhang2021see} systematized potential attack vectors that characterize malicious enclaves and implemented defenses against the vectors. Specifically,  to provide protection from malicious enclaves altering host memory from within the enclave, the authors proposed monitoring \texttt{EENTER} and \texttt{EEXIT} instructions and tracking changes to memory upon exiting the enclave. This monitoring is limited by its implementation, which uses a separate process that connects to the monitored process as a debugger. The monitoring is also limited by the amount of memory which needs to be validated by the monitoring process.

\section{Attack Model}
Our attack targets Windows applications that legitimately use Intel SGX enclaves through common development frameworks such as the Intel and Open Enclave SDKs. The attacker executes as a separate user-mode process on the same system and does not possess kernel privileges or control over the operating system, hypervisor, or processor. We assume that the security guarantees provided by the SGX hardware remain intact throughout the attack.

The victim process creates and executes one or more SGX enclaves as part of its normal operation. Since the attack relies on hijacking an existing enclave invocation, the victim must eventually execute an enclave entry instruction (\texttt{EENTER}). No modification of the victim process’s executable image or the enclave binary itself is required.
 
We assume that the attacker is able to obtain a handle to the victim process with permissions sufficient to modify its virtual memory. Such capabilities are commonly available after compromising another process running under the same user account, through malware already executing on the endpoint or by exploiting an unrelated user-mode vulnerability. In addition, we assume that the attacker can overwrite a small amount of writable enclave-related metadata maintained by the SDK. This may be achieved directly using legitimate Windows interfaces such as \texttt{WriteProcessMemory} or indirectly through an existing memory corruption vulnerability in the victim process.
 
The attacker must also be able to create an enclave that can be loaded by the target system. This assumption is satisfied on systems supporting FLC that are configured to permit third-party enclave launch, on systems executing debug enclaves, or in environments where the attacker can satisfy the platform’s enclave launch policy requirements. Such deployment scenarios are increasingly common in cloud and enterprise environments where SGX2 is available.

Our threat model intentionally excludes attacks against SGX itself. We do not assume vulnerabilities in the processor, the ability to read or modify enclave memory from outside the enclave, bypasses of SGX memory protections, or compromise of Intel’s attestation infrastructure. Nor do we assume administrative privileges, kernel-level malware, or the ability to modify Windows kernel components.

One may argue that an attacker capable of writing to another process’s memory is already highly privileged. However, this capability alone does not provide a stealthy mechanism for executing arbitrary code inside the victim process. Existing process injection techniques typically require additional operations such as allocating executable memory, creating remote threads, hijacking existing threads, or loading malicious modules, all of which generate well-known behavioral artifacts monitored by operating systems and endpoint security products. Our findings show that Windows’ support for cross-process enclave creation, together with writable SDK metadata, enables a different execution path that avoids many of these observable behaviors. Rather than introducing a new memory corruption primitive, Winclave transforms an existing write capability into a process hijacking technique that exhibits a substantially smaller monitoring footprint than conventional Windows process injection methods.

\section{Winclave}

\begin{figure}
    \centering
    \includegraphics[width=1.0\linewidth]{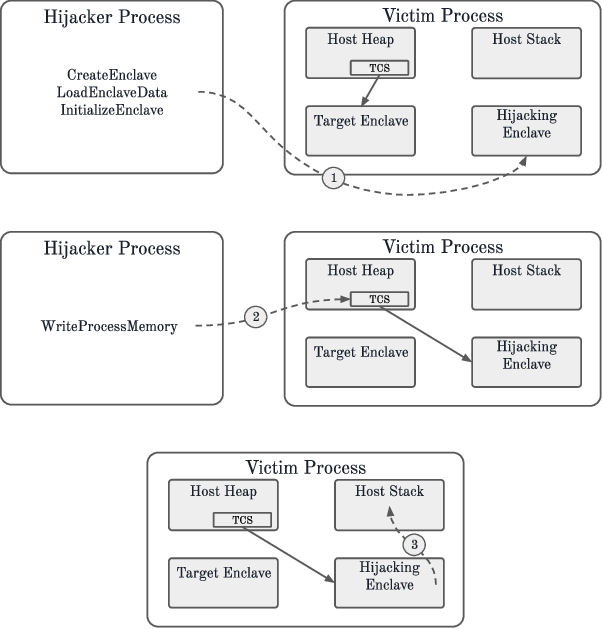}
    \caption{Enclave hijacking steps: (1) The attacker process uses the enclave API (via the patched \texttt{sgx\_common\_enclave} handle) to create an attacker enclave inside the address space of the victim process. (2) The victim's SDK-held TCS pointer is overwritten so the victim's normal \texttt{EENTER} runs attacker enclave code. (3) From inside the enclave, the attacker scans mapped host images and stages an \texttt{EEXIT}-based ROP chain to invoke host APIs}
    \label{fig:hijack-overview}
\end{figure}

Our technique involves creating an attacker-authored enclave in a victim process and causing the victim process to call into that enclave instead of the victim’s intended enclave. The complete flow of the technique is shown in  Fig. \ref{fig:hijack-overview}.

\subsection{Enclave Injection}
As summarized in Section \ref{sec_background}, the Windows API functions \texttt{CreateEnclave}, \texttt{LoadEnclaveData}, and \texttt{InitializeEnclave} are sufficient to prepare an enclave in a target address space\cite{windowsapi2024}. Critically, all of these calls can be made from one process and affect another process. Windows still requires the victim process to execute \texttt{EENTER} from its own context, since the injected enclave code cannot be directly executed by using API functions like \texttt{CreateRemoteThread} or overwriting a standard function pointer. Our attack therefore combines cross-process enclave creation with a technique that causes the victim’s next legitimate enclave entry to run attacker-controlled code.

\subsection{Enclave Hijacking}

Enclaves are entered using the \texttt{EENTER} instruction. This instruction must be executed by the process that has the enclave in its virtual memory. Calls to enclave functions are ultimately handled by the SDK executing an \texttt{EENTER} instruction to enter enclave mode. The processor uses the TCS supplied to locate the enclave’s entry point and enter the enclave at that entry point. Higher-level ECALL and OCALL mechanisms utilized by SDK users are marshaling conventions and abstractions built onto this basic mechanism. Thus, by controlling the value of the TCS that is passed by the victim when executing \texttt{EENTER}, an attacker can control which enclave the execution will be passed to.

The value of the TCS is maintained along with other enclave-related information used by the SDK and is generally stored in the heap as a regular data variable. This will generally be the only value accessible to the host that `links' the enclave and the host, since no other information is needed to call into the enclave. An attacker that can create and initialize an enclave in the address space of the victim’s process and overwrite the SDK’s stored TCS pointer can cause subsequent enclave entries by the victim process to transfer control to the attacker’s enclave.

It is worth noting that this technique can be partially used when the attacked process does not utilize an SGX enclave. In that case, there is no TCS to overwrite, and it is highly unlikely that there would be a usable \texttt{ENCLU} base instruction available in the image. Therefore, an attacker would also  be required to inject a minimal amount of code that could call into the enclave and trigger the execution of that code. One way to do this is by injecting a DLL and calling into the enclave from inside the DLL. This may still be advantageous for an attacker that wishes to hide their malicious code, but it involves slightly different privileges and a different threat model.

\subsection{Process Hijacking}

Once the attacker has created an enclave and overwritten the TCS value, the attacker’s enclave will receive control when the process executes \texttt{EENTER}. At this point, the attacker has multiple options for taking control of the hijacked process. Like any standard enclave, this enclave can read and write to the mapped memory of the entire process, including the host memory, while abiding by the existing page permissions set by the host. As has been shown in the past \cite{zhang2021see}\cite{sgxjail2019}, the functionality of \texttt{EEXIT} can be abused by malicious enclaves to exit to arbitrary host addresses from the enclave similar to the way in which ROP works. Therefore, the attacker’s enclave prepares a ROP chain that begins with the \texttt{EEXIT} instruction.

To gather code gadgets and execute the ROP chain, an attacker can follow an approach similar to JIT-ROP\cite{jitrop2013} and search for gadgets in the mapped images of the victim process. At enclave entry, the existing registers, including the return address-like values defined by the SGX instructions, provide initial anchor addresses in known mappings. Those anchors can then be expanded by parsing the mapped images and scanning within the image boundaries to avoid unmapped accesses.

In order to scan the memory without accessing unmapped memory that would cause a page fault, an attacker can use a side-effect technique like TAP\&CLAW, which was demonstrated by Schwarz et al.\cite{schwarz2019practical}, or safely walk the memory by parsing image data structures such as the Import Address Table (IAT) and noting image boundaries. After scanning and collecting both code gadgets and API addresses, the attacker can manipulate the victim process’s host stack and exit the enclave to invoke APIs only  available from the host. Finally, once the attacker has achieved their goals, they can pass control back to the original enclave or cause any other effect.

Using this technique, an attacker can perform a stealthier and less monitored form of process injection on Windows that is more resilient to modern EDR and operating system monitoring layers than other process injection techniques. Compared with existing approaches, our technique reduces the number of events observable by the host, such as module scanning and loader activity, by performing these operations from within the enclave and avoiding some common executable-allocation APIs.

\section{Implementation}\label{sec_implementation}

To enter an enclave and directly access the registers after \texttt{EENTER}, we developed our own entry point without using an existing SDK. To create enclaves in other processes, we performed runtime patching on \texttt{sgx\_common\_enclave.dll}. The original DLL code calls \texttt{GetCurrentProcess} to retrieve a handle and passes it to the native enclave API (\texttt{CreateEnclave}, etc.). Our hijacking process manually loads \texttt{sgx\_common\_enclave.dll} and replaces the result of these calls with a handle returned from calling \texttt{OpenProcess} on the victim process.

Our prototype for Winclave includes (1) a host tool (\texttt{enclave\_loader}) that performs cross-process enclave creation, loading and initialization after patching \texttt{sgx\_common\_enclave.dll} to accept the handle for the victim’s process; (2) a minimal enclave used for the attack; and (3) Python and C++ utilities needed to build and use the enclave without an SDK.

We implemented Winclave for both the Open Enclave and the Intel SDKs. In both SDKs, the TCS is saved on the heap as part of a structure representing an enclave (or a thread in the enclave) and used without checking or validating the call into the enclave with \texttt{EENTER}. The enclave-side implementation is almost identical for both SDKs, while the attack targeting the TCS differs slightly.

In our implementation of the attacker’s enclave there are four main stages which are described below:
\begin{enumerate}
    \item Scanning for gadgets and API function addresses
    \item Building ROP chains
    \item Enclave exit and re-entry from the host
    \item Restoration of the stack in order to return to normal flow, if required
\end{enumerate}

\subsection{Scanning}
The initial memory addresses available to the attacker always include the output registers of the \texttt{EENTER} instruction. After \texttt{EENTER} executes, the RCX register is guaranteed to be the host address to which execution should return after enclave execution completes. This will be an address in either a DLL address space or the base image of the process. Additionally, the existing stack pointer (RSP) will be an address that belongs to the host stack. Additional registers may be available and used to pass parameters into the enclave, or may be values left over from previous instructions.

To find the base address of the DLL or image from which \texttt{EENTER} was executed, the enclave code traces backward from the address in RCX, looking for the portable executable (PE) magic constant. Once the base address is found, the PE import and export address tables (IAT and EAT, respectively) are parsed to find the addresses of the required API functions. The implementation also scans for code gadgets within the image, avoiding faulting by taking note of the size of the image declared in the PE header and limiting the search to the boundaries of the image. After scanning each image, the addresses of the IAT functions are used to identify additional DLLs and images and recursively scan them.

If \texttt{EENTER} is executed from within a DLL, the first import tables located will not contain addresses for the base image of the process. This does not completely limit the attack, but can reduce the number of gadgets that can be found. In this case, a limited number of addresses on the host stack are scanned for addresses in the 0x7FF000000000 - 0x7FFFFFFFFFFF range, where the Windows kernel typically places images. Relevant addresses are then examined to determine whether they belong to DLLs or the base image. This scan must be limited to avoid causing a page fault by accessing memory below the bottom of the stack.

We assessed the possibility of using the TAP\&CLAW technique described by Schwarz et al. (2019) \cite{schwarz2019practical}, which takes advantage of a side effect of the Intel TSX extension to probe potentially unmapped memory addresses without causing page faults. We attempted to port it to Windows but did not rely on it for our results for two reasons: (1) the side effect it uses is mitigated on some systems, and (2) the technique mistakenly identified non-executable gadgets as code, an issue that we were not able to solve. Instead, our implementation scans the memory based on the available registers and addresses.

\subsection{Building ROP Chains}
The ROP chain is built in the same manner as regular ROP chains. Our implementation uses a list of predefined gadgets needed to build the chain, although a more advanced implementation could include dynamic ROP chain building to account for cases where the desired gadgets are not available. Required gadgets are found during the scanning stage. Once the required gadgets have been located, the host stack is set up with the required gadgets and constants for making API calls, which will be used upon exiting the enclave.

Most of the ROP chains used by the implementation are simple: register setup for an API call, the API call, storing return values as needed, and re-entry into the enclave.

\subsection{Enclave Exit and Re-Entry}
The \texttt{EEXIT} instruction is used to exit the enclave. Before executing \texttt{EEXIT}, the destination address must be placed in the RBX register. This address becomes the first gadget in the ROP chain. To re-enter the enclave at the end of the ROP chain, the final gadget is the host address from which the enclave was entered, as this address should have an \texttt{EENTER} instruction. This is necessary since the \texttt{ENCLU} instruction is unique and is unlikely to appear anywhere else as a usable gadget. Before re-entry, the Asynchronous Exit Pointer (AEP), an address passed in the RCX register that points to a short exception-handling stub in the SDK, is also restored.

\subsection{Original Stack Restoration}
In some cases, the original flow of the program can be restored after the attacker’s enclave has executed. To do this, leftover variables on the host stack are used to identify the base address of the original enclave that was supposed to run and the TCS is restored with that base address. These variables are in consistent locations on the stack, since they are based on the SDK code that loads them and not the user’s code. Restoring the original TCS may require updating both the enclave object on the heap and other locations on the stack where the overwritten TCS value appears. After restoring the original values, the enclave exits to a ROP chain that prepares registers and reaches the original \texttt{EENTER} instruction with a stack that is identical to the original intended stack.
 
\subsection{Additional Implementation Notes}
Our implementation does not attempt to handle static inspection of enclave images at rest or as they are loaded (as opposed to runtime behavior). In principle, an attacker could encrypt the malicious payload within the enclave and include a small loader in the enclave that decrypts it prior to use. This could be addressed in future research.

\section{Evaluation}
\subsection{Evaluation Framework}
In order to compare our attack technique to other Windows process injection techniques, we developed two additional implementations of process injection techniques: a DLL injection program and a thread hijacker program. The DLL injection program writes the path of a DLL to the address space of the victim process and calls \texttt{CreateRemoteThread} on \texttt{LoadLibrary} from \texttt{Kernel32.dll} to load and run the injected DLL. The thread hijacker program obtains a handle for the victim process and allocates a memory region with RWX protections in the victim process into which a short shellcode payload is written. Then, the hijacker suspends the main thread in the victim process by using \texttt{SuspendThread}, sets the thread context to run the shellcode when resumed, and finally resumes the main thread by using \texttt{ResumeThread}. The shellcode calls \texttt{LoadLibrary} to load and run a DLL and then resumes the original suspended thread by calling \texttt{NtContinue} from \texttt{ntdll.dll}. The DLL loaded by the shellcode is identical to the DLL loaded in the DLL injection program. Additionally, we developed victim applications that use enclaves developed both with the Open Enclave and the Intel SDKs.

The desired effect that we chose to develop as a PoC for all attacks was a simple version of IAT hooking \cite{hoglund2006rootkits} in a victim process. All attacks allocate memory for a hook function, write the function to the allocated memory, and change the function pointer in the IAT for a specific function (\texttt{MessageBoxA}) to a hook function. The hook function changes a parameter for calls to \texttt{MessageBoxA} and then completes the call to the original function. The thread hijacker and DLL injection programs perform these actions from within the DLL which is loaded into the memory of the victim process. Winclave performs these actions from within the enclave and exits the enclave to make API calls.

To enable us to hijack the victim process’s enclave for Winclave, we model the leak of a heap address from the attacked process and call \texttt{WriteProcessMemory} from the hijacking process to overwrite the variable holding the TCS. We limit ourselves to enclaves with a single thread, though the technique can be extended to enclaves with multiple threads.

There is no comprehensive way to evaluate process injection techniques and measure their effectiveness, since EDR products can be inconsistent and change based on configuration and setup. They can also change over time, as detection algorithms are updated in order to improve their effectiveness. For example, when running our samples with Microsoft Defender enabled with a standard configuration and cloud-delivered protection enabled, we observed inconsistent outcomes, even on the same system. The DLL injection program was sometimes flagged as malicious, with a \texttt{Behavior:Win32/DefenseEvasion.A!ml} label but was not flagged consistently. Winclave and the thread hijacker program were not flagged at any point.

Given these inconclusive results, we decided to evaluate the techniques based on signals commonly used by EDR and monitoring systems. In particular, we looked at the footprint of the techniques in two different event logging services offered for Windows: Sysmon and ETW.
We consider techniques with a larger number of suspicious events reported to be less stealthy and therefore less effective.

Sysmon is a system service that is packaged as part of Sysinternals and can be installed on Windows. Sysmon includes a kernel-mode driver that monitors and logs events such as process creation, network activity, and filesystem activity. These events are collected and filtered by a service running in user mode. Events collected by Sysmon can be used to detect malicious activity both at runtime and retrospectively, during forensic research, for example.

ETW is a kernel-level infrastructure for tracing events from both the Windows kernel and user applications. ETW providers generate events that are collected by consumers, which can request events from specific providers. Microsoft-Windows-Threat-Intelligence (MWTI) is a special ETW provider that generates security-related events. Events from this provider can only be consumed by processes executing at an Antimalware Protected Process Light (PPL) protection level, a protection level which requires that a program be signed by Microsoft. Generally, EDR programs will execute at this level after being verified and signed by Microsoft. Sysmon also uses ETW as a source of information.

\subsection{Results}
We evaluated Winclave and the other process injection techniques against victim processes utilizing enclaves developed both with the Open Enclave and the Intel SDKs. The techniques were evaluated on a Dell XPS 13 9300 laptop with an i7-1065G7 processor running Windows 10 (20H1 19041) which supports SGX2 but does not support FLC. We also conducted evaluations on the same laptop while running Windows 11 (25H2 26200). The techniques were also tested on cloud-hosted virtual machines that support both SGX2 and FLC. When FLC was not available, we launched the enclaves in enclave debug mode.

\begin{figure}
    \centering
    \includegraphics[width=1\linewidth]{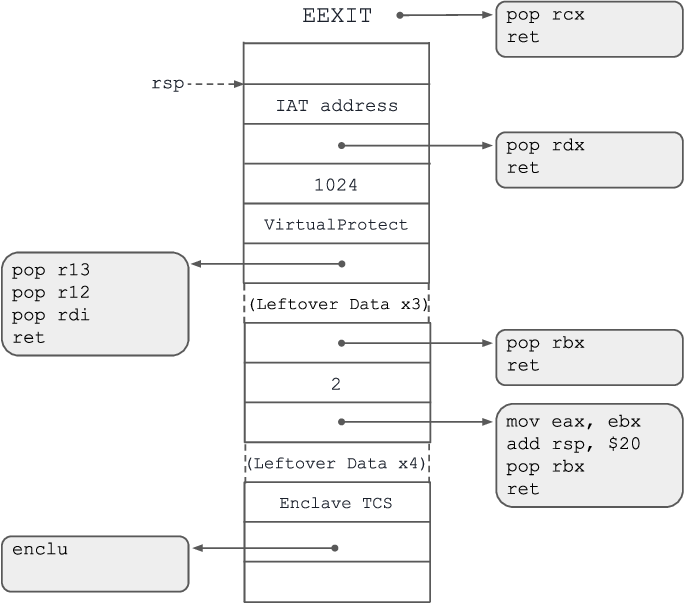}
    \caption{Example of a ROP chain built by Winclave. The chain begins with \texttt{EEXIT} from the enclave and ends by executing \texttt{EENTER} with the TCS address in RBX. The R8 and R9 registers for the call to \texttt{VirtualProtect} are pre-filled by the enclave.}
    \label{fig:ropchain_fig}
\end{figure}

We were successful in using Winclave on applications developed with both the Open Enclave and the Intel SDKs, with minimal differences between the implementations for each SDK. We found sufficient gadgets for both implementations, primarily in standard Windows DLLs (\texttt{User32.dll}, \texttt{ntdll.dll}). An example of a ROP chain built by Winclave is presented in Fig. \ref{fig:ropchain_fig}. We were also able to implement the original stack restoration so that after the attacker’s enclave was executed, execution continued on to the original enclave and the rest of the intended program. All of the techniques we evaluated, including Winclave, were able to perform IAT hooking successfully.

We used Sysmon v15.2 with a basic Sysmon configuration and collected events with relevant event IDs. To enable the consumption of ETW events from MWTI, we used ThreatIntelligenceConsumer\cite{etwti2024}, a PoC published in 2024 which can consume MWTI events that are enabled by default without needing an Antimalware-PPL process or kernel driver. This is possible due to the way the Windows kernel checks permissions for ETW trace sessions that originate from autologgers, which begin to run before the kernel has instantiated any processes. We also consumed events from Microsoft-Windows-Kernel-Memory (MWKM) and Microsoft-Windows-Kernel-Process (MWKP), which provide information about process and memory operations without requiring special handling.
 
The relevant events for the evaluation of each technique on Windows 10 from Sysmon and ETW for each sample's attacker process and victim process are presented in Tables \ref{tab:dll_inject_summary}, \ref{tab:thread_hijack_summary}, and \ref{tab:enclave_hijack_summary}. We omit non-substantial events for detection purposes such as process creation and intended image loading.

We note that on Windows 11, no \texttt{WriteVM} or thread suspension events were reported by ETW-MWTI in any of our scenarios despite the fact that these types of events were reported for other, benign processes. The reasons for this are unclear. It is possible that these types of events are not enabled by default for every process in Windows 11, limiting the ability to consume them with ThreatIntelligenceConsumer.

\begin{table}
    \caption{Summary of monitored events for DLL Injection scenario}
    \centering
    \begin{tabular}{|>{\centering\arraybackslash}p{0.05\linewidth}|>{\centering\arraybackslash}p{0.17\linewidth}|>{\centering\arraybackslash}p{0.18\linewidth}|>{\centering\arraybackslash}p{0.4\linewidth}|}\hline
         \#&  Process (Attacker/ Victim)&  Event Source&  Event\\\hline
         1&  Both&  Sysmon&  Process Access from Attacker to Victim\\\hline
         2&  Attacker&  ETW-MWTI&  \texttt{WriteVM} by Attacker to Victim\\ \hline
 3& Both& Sysmon&\texttt{CreateRemoteThread} by Attacker in Victim\\\hline
 4& Victim& Sysmon&\texttt{ImageLoad} of injected DLL\\\hline
 5& Victim& ETW-MWKP&\texttt{ImageLoad} of attacker's DLL\\\hline
 6& Victim& ETW-MWKM&Arbitrary Code Guard warning for RWX mapping\\\hline
 7& Victim& ETW-MWTI&\texttt{AllocVM} by Victim in Victim\\\hline
    \end{tabular}
    \label{tab:dll_inject_summary}
\end{table}

\begin{table}
    \caption{Summary of monitored events for Thread Hijacking scenario}
    \centering
    \begin{tabular}{|>{\centering\arraybackslash}p{0.05\linewidth}|>{\centering\arraybackslash}p{0.17\linewidth}|>{\centering\arraybackslash}p{0.18\linewidth}|>{\centering\arraybackslash}p{0.4\linewidth}|}\hline
         \#&  Process (Attacker/ Victim)&  Event Source&  Event\\\hline
         1&  Both&  Sysmon&  Process Access from Attacker to Victim\\\hline
         2&  Attacker&  ETW-MWTI&  Thread Suspension by Attacker in Victim\\\hline
 3& Attacker& ETW-MWKM&Arbitrary Code Guard warning for RWX mapping\\\hline 
 4& Attacker& ETW-MWTI&\texttt{AllocVM} by Attacker in Victim\\\hline
 5& Attacker& ETW-MWTI&\texttt{WriteVM} by Attacker in Victim\\\hline
 6& Attacker& ETW-MWTI&Thread Resumption by Attacker in Victim\\\hline
 7& Victim& Sysmon&\texttt{ImageLoad} of attacker's DLL\\\hline
 8& Victim& ETW-MWKP&\texttt{ImageLoad} of attacker's DLL\\ \hline
 9& Victim& ETW-MWKM&Arbitrary Code Guard warning for RWX mapping\\\hline
 10& Victim& ETW-MWTI&\texttt{AllocVM} by Victim in Victim\\\hline
    \end{tabular}
    \label{tab:thread_hijack_summary}
\end{table}

\begin{table}
    \caption{Summary of monitored events for Winclave scenario}
    \centering
    \begin{tabular}{|>{\centering\arraybackslash}p{0.05\linewidth}|>{\centering\arraybackslash}p{0.17\linewidth}|>{\centering\arraybackslash}p{0.18\linewidth}|>{\centering\arraybackslash}p{0.4\linewidth}|}\hline
         \#&  Process (Attacker/ Victim)&  Event Source&  Event\\\hline
         1&  Both&  Sysmon&  Process Access from Attacker to Victim\\\hline
         2&  Attacker&  ETW-MWTI&  \texttt{WriteVM} by Attacker in Victim\\\hline
 3& Victim& ETW-MWKM&Arbitrary Code Guard warning for RWX mapping\\\hline 
 4& Attacker& ETW-MWTI&\texttt{AllocVM} by Attacker in Victim\\\hline
    \end{tabular}
    \label{tab:enclave_hijack_summary}
\end{table}

\section{Mitigation and Defenses}
We assessed the effectiveness of existing defenses for malicious enclaves, and other possible defenses, against Winclave. Table \ref{tab:defense_summary} summarizes the applicability and limitations of the defenses when used against Winclave, which are also described below.

\begin{table}
    \caption{Summary of possible defenses}
    \centering
    \begin{tabular}{|>{\centering\arraybackslash}p{0.17\linewidth}|>{\centering\arraybackslash}p{0.34\linewidth}|>{\centering\arraybackslash}p{0.34\linewidth}|}\hline
           \textbf{Defense}&  \textbf{Applicability}&  \textbf{Limitations}\\\hline
           Control Flow Integrity&  Could be applicable to the return addresses if hardware-backed, and could apply if developed specifically for the TCS&  No existing implementation for TCS protection\\\hline
           Memory Randomization&  Could limit gadget scanning from within DLLs&  Base images are not effectively randomized on Windows\\\hline
  SGX-Bouncer& Could track the enclave entry and exit and detect stack changes&No Windows implementation\\\hline 
  OS Monitoring& Could track enclave creation&No Windows implementation\\\hline
 SGXJail& Applicable in some use cases&Applicable if all enclaves are executed in SGXJail; no equivalent Windows mechanism to use for implementation\\\hline
 SGXProxy (our proposed defense)& Applicable in some use cases&Applicable only if the enclave receives data and not memory addresses\\\hline
    \end{tabular}
    \label{tab:defense_summary}
\end{table}

\subsection{Control Flow Integrity}
Standard control flow integrity mechanisms \cite{abadi2009cfi} such as Control Flow Guard (CFG) \cite{windows2024cfg} may be capable of defending against some elements of Winclave. Existing forward-edge mechanisms such as indirect call checks are irrelevant, since the transition into the malicious enclave is based on the TCS and not a function pointer. Backward-edge mechanisms such as return address protection may be useful if they are hardware-backed (e.g., hardware-based shadow stack). Targeted integrity checks for the address of the TCS could be developed but would need to effectively protect the TCS values which are only decided at runtime when the enclave’s memory is allocated.

\subsection{Memory Randomization}
Memory randomization mechanisms like address space layout randomization (ASLR) do not fundamentally limit Winclave’s scanning stage unless they randomize the text region of the base image. In that case, memory randomization would make it more difficult to find gadgets when \texttt{EENTER} is executed from within a DLL, since addresses from the image could not be easily identified on the stack. Additionally, memory randomization could make it more difficult to consistently find the heap address of the TCS to overwrite, as we assume the attacker has knowledge of this address when executing the attack.
 
\subsection{Monitoring}
SGX-Bouncer \cite{zhang2021see} systematizes malicious-enclave host effects and proposes two Linux-oriented mitigations: (1) track \texttt{EENTER} by manipulating TCS page tables and handling faults, and (2) track \texttt{EEXIT} by combining debug-control techniques with a monitor process.

These mitigations could theoretically detect both the access of the injected TCS for \texttt{EENTER} and the exit from the enclave, allowing the host to monitor the stack for changes. We did not port SGX-Bouncer to Windows in order to evaluate it against our attack. Their published implementation and OS assumptions are not easily transferable to the closed-source Windows SGX driver.

In general, EDR software running on the system that would want to monitor the internal memory of enclaves would be limited by the memory protections that SGX is based on. As mentioned above in Section \ref{sec_background}, the initial memory loaded to an enclave is visible to the operating system as well as the API calls themselves. We are not aware of existing software for Windows which is able to display whether SGX enclaves are currently allocated or monitor their lifetime. There is no documented user or kernel API for enumerating enclaves. Kernel-level hooks on the Windows API enclave management functions could achieve higher observability, but maintaining such hooks on the Windows kernel would encounter kernel self-protection mechanisms such as Kernel Patch Protection (i.e., PatchGuard). Instead, it would be more relevant to provide additional telemetry information to logging services such as Sysmon and ETW which can be monitored.

\subsection{Enclave Isolation}

SGXJail \cite{sgxjail2019} sandboxes untrusted enclave execution in a separate Linux process with \texttt{seccomp}-limited syscalls and limited shared memory with the host process, reducing the blast radius if the enclave compromises its immediate host process. The existing implementation of SGXJail is not adaptable for our use case, since there is no way to limit calls to the Windows kernel at the same granular level. The closest equivalent to \texttt{seccomp} for Windows is AppContainer\cite{windowsappcontainer2025}, which can only limit some general sets of APIs at a non-granular level. Additionally, our threat model differs from that assumed by SGXJail. SGXJail is designed to execute untrusted enclaves, which are intentionally placed in a sandbox. In our case, Winclave hijacks an existing trusted enclave by replacing the call to it with a call to an untrusted enclave. Theoretically, if Windows provided a mechanism equivalent to \texttt{seccomp}, \textit{all} enclaves could be executed in sandboxes, allowing SGXJail to be fully adapted to this use case.

\subsection{SGXProxy}
\begin{figure}
    \centering
    \includegraphics[width=1\linewidth]{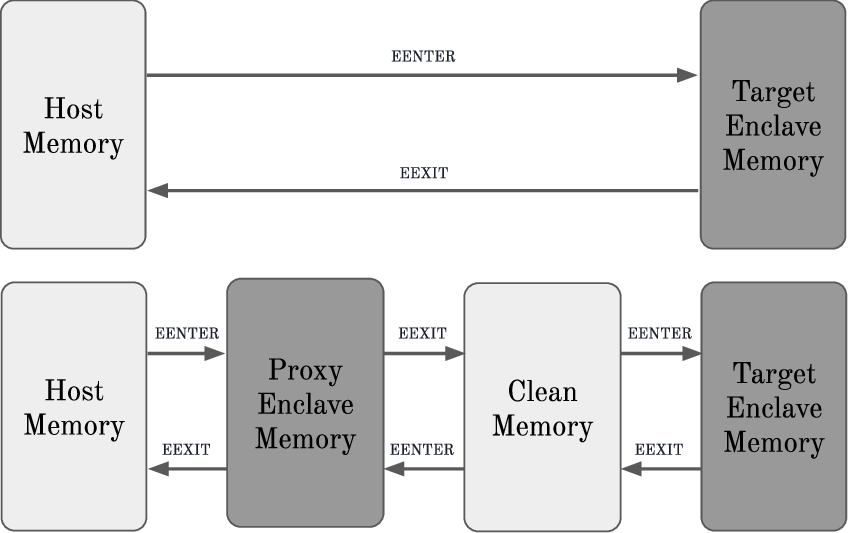}
    \caption{Comparison of the standard enclave entry and exit (above) and SGXProxy enclave entry and exit (below)}
    \label{fig:SGXProxy_fig}
\end{figure}

We propose SGXProxy, a strategy similar to SGXJail for enclave isolation in our case, and develop a prototype for it, taking into account the limitations in using SGXJail. As noted and analyzed in the paper proposing SGXJail, the primitives that allow malicious enclaves to attack the host are arbitrary memory read, arbitrary memory write, and arbitrary \texttt{EEXIT}. We propose that these primitives can be limited by only calling into the enclave from `beyond' another enclave. The flow of this technique is shown in Fig. \ref{fig:SGXProxy_fig} and described below.

\subsubsection{Proxy Mechanism}
At the start of the host process, we create a \textit{proxy enclave} at a constant offset in the memory, such that the TCS for the enclave is also at a constant address. The host then allocates new stack and code regions for the use of the proxy enclave and passes the addresses into the proxy enclave. Then, the host creates and initializes the target enclave.
 
After both enclaves are created and initialized, all calls into the target enclave begin by calling into the proxy enclave. The proxy enclave switches the stacks, moving from the regular host stack to the `clean' stack and copies the structures that store host arguments onto the clean stack as well.
 
Once all of the information needed for the target enclave has been copied onto the clean stack, the proxy enclave clears any registers that contain information about the host. Then, the proxy enclave exits to the clean code region. The clean code region contains a minimal amount of code that executes the actual entry into the target enclave and handles exceptions from the target enclave. When the target enclave is finished executing, it exits into the clean code region, which reenters the proxy enclave. The proxy enclave copies results from the clean stack back to the host and exits to the host.

\subsubsection{Proxy Enclave Effect}
\begin{figure}
    \centering
    \includegraphics[width=1\linewidth]{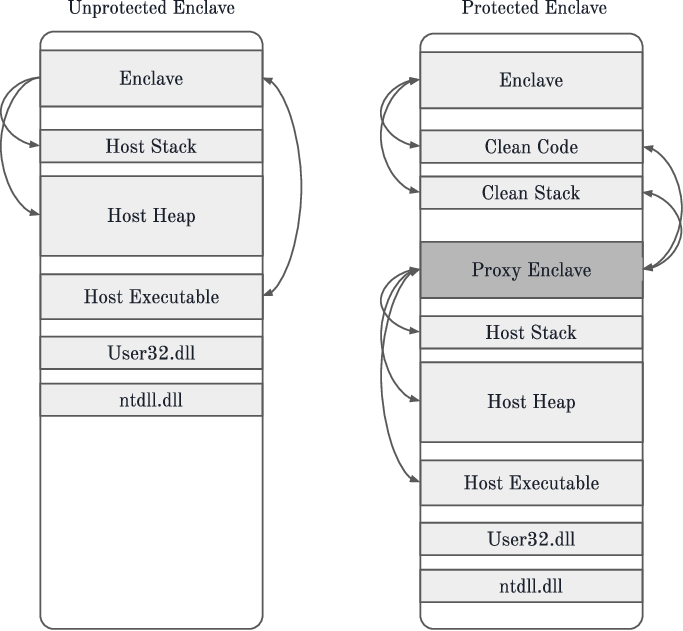}
    \caption{Layout of memory for standard enclaves (left) and enclaves accessed through a proxy enclave (right). The enclave on the right can only access the relevant host memory reliably through the proxy enclave, limiting possible attacks by that enclave.}
    \label{fig:SGXProxy_layout_fig}
\end{figure}

Assuming that the arguments passed by the host do not include pointers into the host’s memory and that the clean regions are allocated at random offsets, this greatly limits the attack surface available to the hijacking enclave, as illustrated in Fig. \ref{fig:SGXProxy_layout_fig}. As described above in Section \ref{sec_implementation}, the hijacking enclave has access to the RCX register, which contains a pointer to the next instruction outside of the enclave, and the RSP register, which holds the pointer to the outside stack. Since both of these point to the clean regions, the hijacking enclave will not be able to scan the host’s memory without risking a page fault.
 
Note that without using the proxy enclave, we would be unable to hide the host’s stack and code regions from the hijacking enclave. This is because we ultimately need to exit the enclave, which requires restoring the host’s stack pointer and instruction pointer which need to be stored in a location that is accessible upon enclave exit but inaccessible from within the attacker’s enclave. The proxy enclave is the only memory region which meets those conditions.
 
The proxy enclave itself is not vulnerable to the hijacking technique if its TCS is at a constant address that can be referenced as a constant in code and not loaded from the heap. Theoretically, an attacker could attempt to race the victim process and create the enclave at the same address before the host, but then the host would be unable to create the proxy enclave, and the attack would be detected.

\subsubsection{Implementation and Evaluation}

In a real-world setting, this defense requires the host to ensure that the arguments passed to the enclave do not disclose information (such as pointers) about the host’s memory, which could be used as base addresses for memory scanning. We successfully implemented a basic PoC for this defense, designed to protect enclaves developed using the Open Enclave SDK with ECALLs  that use simple parameters: multiple integer input parameters and a single integer output parameter.

To evaluate SGXProxy’s performance, we measure the run time of ECALLs made with and without the proxy enclave by our PoC in a standard cloud environment with an Azure DC2ds\_v3 machine. We use an efficient version of the \texttt{memcpy} function from the musl libc implementation.

\begin{figure}
    \centering
    \includegraphics[width=1\linewidth]{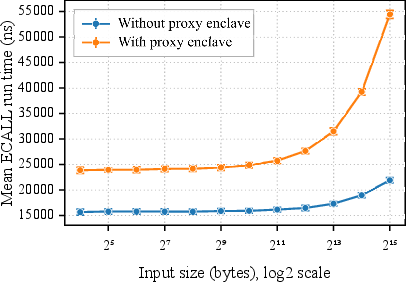}
    \caption{Performance results (Input size vs. Mean ECALL run time) for the SGXProxy PoC in a cloud environment}
    \label{fig:sgxproxy_perf}
\end{figure}

The ECALL functions in our PoC receive arrays of 64-bit integers as input and compute their product, returning a single 64-bit integer product. We select multiple array sizes, measure ECALLs for each size 25,000 times, and present the average results for the evaluation in Fig. \ref{fig:sgxproxy_perf}. As can be seen in the figure, the additional ECALL run time introduced by SGXProxy is consistent for most small input sizes and becomes more significant for larger inputs.  The additional run time introduced by SGXProxy comes from two sources: (1) the additional enclave entry and exit, and (2) copying the arguments from the host memory to the clean memory region. The run time added by copying arguments could be avoided in the future for some scenarios by loading input data directly into the clean memory region.

\section{Discussion}

Ultimately, our technique is successful in hijacking one process from another, without using well-known attack vectors. While using \texttt{WriteProcessMemory} can still be suspicious, we do not need to use additional monitored API functions to allocate or execute new code regions in the attacked process such as \texttt{CreateRemoteThread} and \texttt{SuspendThread}.

As we can see in the tables which summarize the monitored events for each scenario, there are some events which are monitored in all scenarios, such as process access and the final allocation of the hook function. There are also unique events for both the DLL injection and the thread hijacking scenarios which are intentionally monitored as known attack vectors. These are the \texttt{CreateRemoteThread} and \texttt{ImageLoad} events in the DLL Injection scenario, and the Thread operations and RWX allocation in the thread hijacking scenarios. The sole unique event for the enclave hijacking attack vector is the \texttt{WriteVM} operation which is used to overwrite the address of the TCS. This suggests that the event logging services tested would not be sufficient for monitoring and detecting this attack vector.

The real-world impact of this technique is limited by the threat model presented in Section IV. An attacker is still limited to systems which support and allow the creation of the attacker's enclaves, along with the ability to overwrite a specific piece of heap data. The use of SGXProxy or similar defenses would also limit an attacker.

\section{Conclusion}
This paper investigated the security implications of Windows cross-process SGX enclave creation and showed that this capability can be abused as a process-hijacking primitive. We presented Winclave, a technique that redirects legitimate enclave execution into an attacker-controlled enclave by modifying writable SDK metadata, avoiding many of the mechanisms employed by conventional Windows process injection techniques. We demonstrated Winclave, a practical attack against applications developed with both the Intel and the Open Enclave SDKs, and compared its observable behavior to that of established injection methods, using Sysmon and ETW telemetry. Our results show that Winclave is able to perform process hijacking while producing a substantially smaller monitoring footprint than traditional techniques.

In addition to demonstrating the attack, we examined the applicability of existing defenses against malicious enclaves in the Windows ecosystem and found that many proposed solutions either target Linux or do not address the attack model examined in this paper. To mitigate Winclave, we proposed SGXProxy, a defense that confines malicious enclaves by entering them through a proxy enclave and limits the attack surface with moderate runtime overhead. More broadly, our findings highlight that enclave management interfaces and SDK metadata constitute part of the trusted computing base and should receive the same level of protection and monitoring as traditional process execution mechanisms.
 
\bibliographystyle{IEEEtran}
\bibliography{sources}

\newpage

\vfill

\end{document}